\documentclass[11pt,a4paper]{article}

\usepackage[margin=20mm]{geometry}
\usepackage[T1]{fontenc}
\usepackage{lmodern}
\usepackage{microtype}
\usepackage{amsmath,amssymb,bm}
\usepackage{booktabs}
\usepackage{graphicx}
\usepackage{subcaption}
\usepackage[round,authoryear]{natbib}
\usepackage{xcolor}
\usepackage{tikz}
\usetikzlibrary{arrows.meta,positioning,calc,decorations.pathmorphing}
\usepackage[colorlinks=true,linkcolor=blue!60!black,citecolor=blue!60!black,urlcolor=blue!60!black]{hyperref}
\usepackage[capitalize,noabbrev]{cleveref}

\title{\Large UNsim-MFD: An open source hybrid differentiable traffic simulator with link transmission model and MFD-based bathtub model---a technical overview}
\author{Toru Seo}
\date{December 2026}

\begin{document}

\maketitle

\begin{abstract}
	This paper presents an overview of UNsim-MFD, a hybrid differentiable macroscopic traffic simulator that couples the Link Transmission Model (LTM) with a Macroscopic Fundamental Diagram (MFD)-based generalized bathtub model, and summarizes benchmark results on a two-layer Sioux Falls network.
	In the hybrid formulation, arterial or freeway corridors are represented as LTM-based network, whereas urban street areas are aggregated into bathtub reservoirs governed by an MFD.
	Active trips inside each area are tracked by exit node, destination, and completion-distance bin, which enables exact coupling with dynamic user optimal (DUO) route choice and end-to-end reverse-mode AD.
	On a two-layer testbed that places the Sioux Falls freeway network above a five-by-eight urban street grid, we compare a full LTM reference against a hybrid bathtub representation that aggregates the congested central street subgrid across MFD calibration, toll-free traffic states, and dynamic freeway congestion pricing.
	The calibrated bathtub representation reproduces link volumes and aggregate vehicle accumulations closely, while exhibiting structural differences in off-ramp queue spillback and local street delays.
	Under gradient-based freeway toll optimization, both representations converge without non-finite gradients and achieve total travel time reductions of about 20{\%}, with broadly matching link-averaged temporal toll profiles.
	UNsim-MFD is released as an open-source software at \url{https://github.com/UXsim-dev/UNsim-MFD}.
\end{abstract}


\section{Introduction}
\label{sec:intro}

Macroscopic dynamic traffic assignment models typically adopt either a link-based or an area-based representation of road networks.
Link-based models such as the {\it Link Transmission Model (LTM)} \citep{Kuwahara2001duo,Yperman2007} capture kinematic wave propagation, queue spillback, and turning conflicts at individual intersections, which makes them well suited for freeway corridors and major interchanges.
Conversely, area-based models grounded in the {\it Macroscopic Fundamental Diagram (MFD)} \citep{mahmassani1984nfd,Daganzo2007,Geroliminis2007mfd} and the {\it bathtub model} \citep{vickrey2020mfd,Jin2020bathtub} describe urban street networks through aggregate vehicle accumulation and space-mean speed, avoiding link-level modeling of dense local streets \citep{Mariotte2017,Lamotte2018}.
Combining both representations in a single hybrid framework allows freeways and ramps to be modeled at link resolution while representing surrounding urban street grids as macroscopic areas \citep{Mariotte2019}.

We propose {\it UNsim-MFD}, a hybrid differentiable traffic simulator built upon {\it UNsim} \citep{Seo2026unsim}, an end-to-end differentiable LTM network simulator with dynamic user optimal \citep{ran1993dta,Kuwahara2001duo} assignment/route choice principle.
In order to support gradient-based parameter calibration and dynamic traffic control optimization, UNsim-MFD integrates the generalized bathtub model of \citet{Jin2020bathtub} directly into the LTM network loading and dynamic route choice loop.
Specifically, each area is coupled to LTM links at its entry and exit nodes, uses a continuously differentiable MFD \citep{delCastillo2012}, and propagates gradients through the entire simulation horizon via reverse-mode automatic differentiation (AD).
UNsim-MFD is implemented in Python and JAX by extending UNsim, and released as an open-source software at \url{https://github.com/UXsim-dev/UNsim-MFD} under Apache 2.0 license.

This paper presents the mathematical formulation, numerical implementation, and AD design of UNsim-MFD, and to report benchmark results on a two-layer Sioux Falls testbed.
A transparent specification of the implemented equations, design choices, observed behavior, and limitations are described first.
Then, in the benchmark study, the Sioux Falls network \citep{LeBlanc1975} is modeled as an upper-layer freeway system connected via ramps to a lower-layer urban street grid, enabling direct comparison between a full LTM network and a hybrid bathtub model under MFD calibration.

The rest of this paper is organized as follows.
\Cref{sec:model} describes the hybrid traffic flow model, including the LTM links, the generalized bathtub area model, dynamic route choice, and numerical discretization for AD.
\Cref{sec:testbed} defines the two-layer Sioux Falls testbed scenario, its demand profile, and the MFD calibration formulation.
\Cref{sec:results} presents the benchmark results for MFD calibration, comparison between LTM-only simulation and LTM-bathtub hybrid simulation, and dynamic congestion pricing optimization on them.
\Cref{sec:conclusion} concludes the paper by summarizing the findings and technical limitations.

\section{Hybrid Network Traffic Flow Model}
\label{sec:model}

This section describes the mathematical formulation and numerical implementation of UNsim-MFD.
We first summarize the hybrid network topology and link-level dynamics, then formulate the area-based bathtub model and dynamic route choice, and finally detail the time-distance discretization that maintains differentiability.

\subsection{Hybrid Network Representation and LTM Links}
\label{sec:ltm}

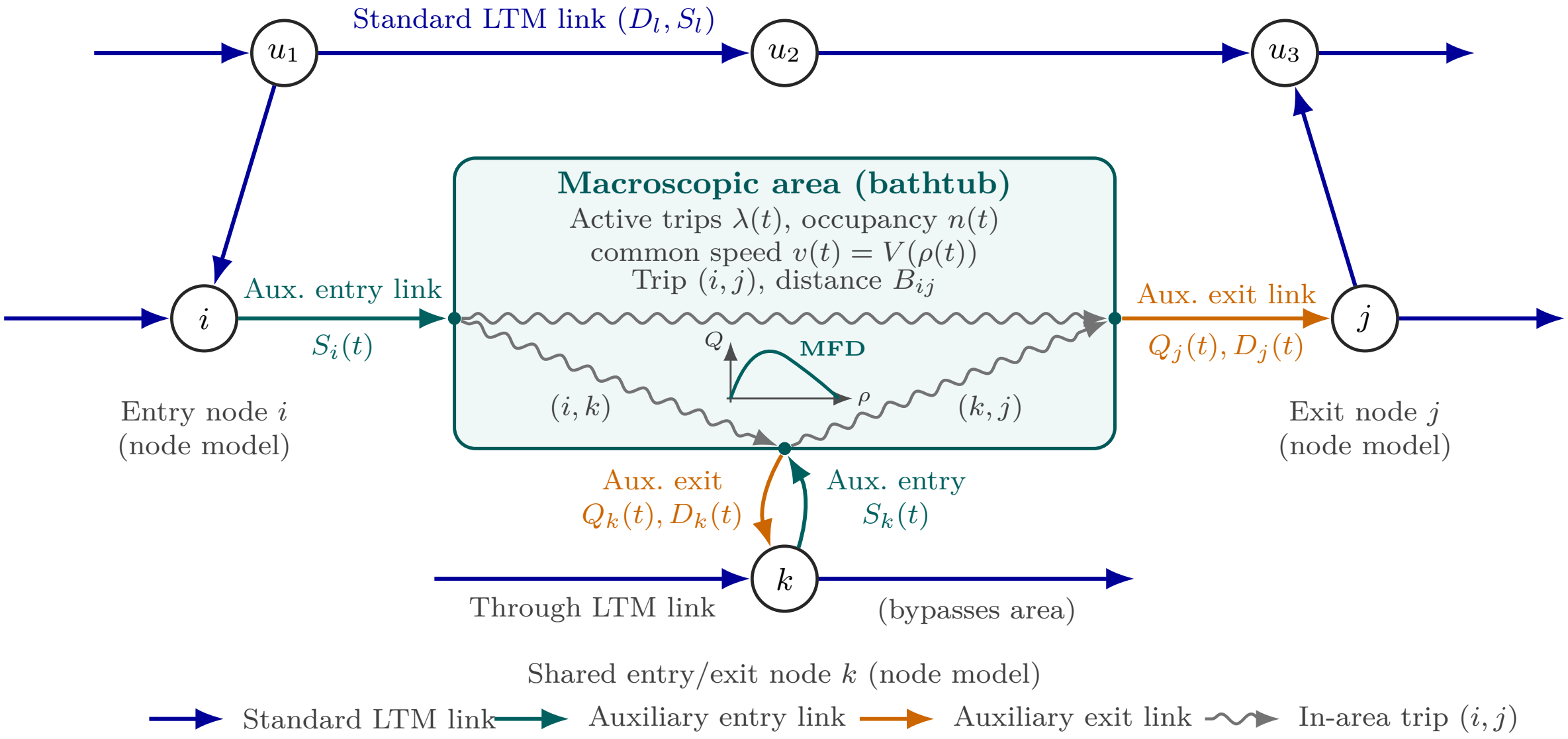
\begin{figure}[tbp]
	\centering
	\begin{tikzpicture}[
		>=Latex,
		font=\small,
		physnode/.style={circle, draw=black!85, fill=white, line width=0.9pt, minimum size=6.5mm, inner sep=0pt, font=\footnotesize\bfseries},
		port/.style={circle, fill=teal!70!black, inner sep=1.3pt},
		ltmlink/.style={->, line width=1.15pt, draw=blue!60!black},
		entrylink/.style={->, line width=1.1pt, draw=teal!75!black},
		exitlink/.style={->, line width=1.1pt, draw=orange!80!black},
		trip/.style={->, line width=0.85pt, draw=black!55,
			decorate, decoration={snake, amplitude=1.4pt, segment length=8.5pt, pre length=2pt, post length=5pt}},
		note/.style={font=\scriptsize, text=black!75, align=center}
	]
		% --- Macroscopic area (bathtub) ---
		\draw[rounded corners=6pt, fill=teal!6, draw=teal!70!black, line width=0.95pt]
			(4.5, 1.45) rectangle (11.1, 4.35);
		\node[font=\footnotesize\bfseries, text=teal!70!black] at (7.8, 4.08)
			{Macroscopic area (bathtub)};
		\node[note] at (7.8, 3.56)
			{Active trips $\lambda(t)$, occupancy $n(t)$\\common speed $v(t) = V(\rho(t))$};

		% Area ports (internal ends of auxiliary links)
		\node[port] (pi) at (4.5, 2.75) {};
		\node[port] (pj) at (11.1, 2.75) {};
		\node[port] (pk) at (7.8, 1.45) {};

		% --- Physical nodes ---
		% Upper LTM corridor
		\node[physnode] (u1) at (2.8, 5.4) {$u_1$};
		\node[physnode] (u2) at (7.8, 5.4) {$u_2$};
		\node[physnode] (u3) at (12.8, 5.4) {$u_3$};

		% Area boundary nodes
		\node[physnode] (ni) at (2.0, 2.75) {$i$};
		\node[physnode] (nj) at (13.6, 2.75) {$j$};
		\node[physnode] (nk) at (7.8, 0.15) {$k$};

		% --- Upper LTM links ---
		\draw[ltmlink] (0.9, 5.4) -- (u1);
		\draw[ltmlink] (u1) -- node[above, note, text=blue!60!black, yshift=1pt] {Standard LTM link $(D_l, S_l)$} (u2);
		\draw[ltmlink] (u2) -- (u3);
		\draw[ltmlink] (u3) -- (14.7, 5.4);

		% Connector LTM links between upper corridor and boundary nodes
		\draw[ltmlink] (u1) -- (ni);
		\draw[ltmlink] (nj) --  (u3);

		% External LTM / origin-destination connectors at i and j
		\draw[ltmlink] (0.0, 2.75) --  (ni);
		\draw[ltmlink] (nj) --  (15.6, 2.75);

		% Through LTM links at shared node k
		\draw[ltmlink] (4.3, 0.15) -- node[below, note, yshift=-1pt] {Through LTM link} (nk);
		\draw[ltmlink] (nk) -- node[below, note, yshift=-1pt] {(bypasses area)} (11.3, 0.15);

		% --- Auxiliary entry and exit links ---
		\draw[entrylink] (ni) -- node[above, note, text=teal!75!black] {Aux.\ entry link}
			node[below, note, text=teal!75!black] {$S_i(t)$} (pi);
		\draw[exitlink] (pj) -- node[above, note, text=orange!80!black] {Aux.\ exit link}
			node[below, note, text=orange!80!black] {$Q_j(t), D_j(t)$} (nj);

		\draw[exitlink] (pk) to[bend right=24] node[left, note, text=orange!80!black, xshift=-2pt] {Aux.\ exit\\$Q_k(t), D_k(t)$} (nk);
		\draw[entrylink] (nk) to[bend right=24] node[right, note, text=teal!75!black, xshift=2pt] {Aux.\ entry\\$S_k(t)$} (pk);

		% --- In-area trips (entry-exit pairs, non-crossing) ---
		\draw[trip] (pi) -- node[above, note, yshift=2pt] {Trip $(i,j)$, distance $B_{ij}$} (pj);
		\draw[trip] (pi) -- node[below left, note, xshift=2pt, yshift=1pt] {$(i,k)$} (pk);
		\draw[trip] (pk) -- node[below right, note, xshift=-2pt, yshift=1pt] {$(k,j)$} (pj);

		% --- Mini MFD schematic inside area ---
		\begin{scope}
			\draw[->, line width=0.55pt, black!70] (7.22, 1.95) -- (8.48, 1.95)
				node[right, font=\tiny, inner sep=1pt, text=black!80] {$\rho$};
			\draw[->, line width=0.55pt, black!70] (7.26, 1.91) -- (7.26, 2.52)
				node[left, font=\tiny, inner sep=1.5pt, text=black!80] {$Q$};
			\draw[line width=0.95pt, teal!75!black]
				(7.26, 1.95) .. controls (7.44, 2.48) and (7.66, 2.48) .. (7.84, 2.35)
				.. controls (8.04, 2.21) and (8.20, 2.08) .. (8.34, 1.95);
			\node[font=\tiny\bfseries, text=teal!75!black] at (8.28, 2.45) {MFD};
		\end{scope}

		% --- Node role labels ---
		\node[note, below=3.5mm of ni] {Entry node $i$\\(node model)};
		\node[note, below=3.5mm of nj] {Exit node $j$\\(node model)};
		\node[note, below=3.5mm of nk] {Shared entry/exit node $k$ (node model)};

		% --- Legend ---
		\begin{scope}[shift={(1.45, -1.25)}]
			\draw[ltmlink] (0, 0) -- (0.75, 0);
			\node[note, right] at (0.8, 0) {Standard LTM link};

			\draw[entrylink] (3.45, 0) -- (4.2, 0);
			\node[note, right] at (4.25, 0) {Auxiliary entry link};

			\draw[exitlink] (7.1, 0) -- (7.85, 0);
			\node[note, right] at (7.9, 0) {Auxiliary exit link};

			\draw[trip] (10.55, 0) -- (11.3, 0);
			\node[note, right] at (11.35, 0) {In-area trip $(i,j)$};
		\end{scope}
	\end{tikzpicture}
	\caption{Schematic representation of the hybrid network coupling between standard LTM links and a macroscopic bathtub area governed by MFD.}
	\label{fig:hybrid_schematic}
\end{figure}

A hybrid road network is represented as a directed graph consisting of nodes, standard LTM links, and one or more macroscopic areas (i.e., bathtubs), as illustrated in \cref{fig:hybrid_schematic}.
Each area connects to the rest of the network through designated entry nodes and exit nodes.
At every entry node $i$ of an area, an auxiliary entry link receives vehicles entering the area from upstream LTM links or origin connectors; at every exit node $j$, an auxiliary exit link discharges vehicles that have completed their travel distance inside the area into downstream LTM links or destinations.

Each standard LTM link $l$ is characterized by its length $d_l$, free-flow speed $u_l$, capacity $q_l^{\star}$, backward wave speed $w_l$, and jam density $\kappa_l = q_l^{\star}(1/u_l + 1/w_l)$.
Its state is represented by the cumulative inflow $N_l^{U}(t)$ and cumulative outflow $N_l^{D}(t)$, disaggregated by destination $s$ to track turning proportions.
Following the triangular fundamental diagram of the LTM \citep{Yperman2007}, the sending flow $D_l(t)$ and receiving flow $S_l(t)$ over a discrete time step $\Delta t$ are determined from the shifted cumulative curves:
\begin{subequations}
	\label{eq:ltm}
	\begin{align}
		D_l(t) &= \min\!\left\{q_l^{\star}, \ \frac{N_l^{U}(t + \Delta t - d_l / u_l) - N_l^{D}(t)}{\Delta t}\right\}, \\
		S_l(t) &= \min\!\left\{q_l^{\star}, \ \frac{N_l^{D}(t + \Delta t - d_l / w_l) + \kappa_l d_l - N_l^{U}(t)}{\Delta t}\right\}.
	\end{align}
\end{subequations}
At each node, incoming sending flows and outgoing receiving flows are resolved by a macroscopic node model, Incremental Node Model \citep{flotterod2011node}.
Because vehicles entering or leaving an area interact with LTM links strictly through standard node models at the boundary nodes, merging, diverging, and destination-specific FIFO propagation are handled uniformly across the entire hybrid network \citep{Seo2026unsim}.

\subsection{Generalized Bathtub Model Based on MFD}
\label{sec:bathtub}

Each macroscopic area follows a multi-commodity specialization of the generalized bathtub model of \citet{Jin2020bathtub}, where commodities correspond to entry-exit pairs $(i, j)$ and all active vehicles share a single space-mean speed.
Let $L$ denote the total lane length of the street network represented by the area, and let $B_{ij} > 0$ denote the deterministic trip distance from entry $i$ to exit $j$.
By default, $B_{ij}$ is determined from node coordinates as the product of a detour factor and either the Euclidean or Manhattan distance; alternatively, pair-specific distances may be supplied directly.

Let $\lambda(t)$ denote the number of active trips currently traveling inside the area at time $t$, and let $Q_j(t)$ denote the number of trips that have completed their distance $B_{ij}$ and are queued at exit $j$ waiting for downstream capacity.
In \citet{Jin2020bathtub}, completed trips do not contribute to active accumulation.
However, when exit queues physically occupy streets inside the area, they may reduce the area speed.
Therefore, UNsim-MFD defines the effective occupancy $n(t)$ using a user-selected subset $J_{\mathrm{in}}$ of exit nodes whose queues occupy the area:
\begin{equation}
	\label{eq:occupancy}
	n(t) = \lambda(t) + \sum_{j \in J_{\mathrm{in}}} Q_j(t).
\end{equation}
When $J_{\mathrm{in}} = \emptyset$, we recover $n(t) = \lambda(t)$ as in \citet{Jin2020bathtub}.
The per-lane density is $\rho(t) = n(t) / L$, and all active vehicles travel at the common speed $v(t) = V(\rho(t))$.

In order to enable gradient-based calibration of the MFD without slope discontinuities at critical density, UNsim-MFD adopts the negative-power flow-density relation of \citet{delCastillo2012} alongside piecewise-linear triangular and trapezoidal options.
With free-flow speed $u$, backward wave speed $w$, jam density $\kappa$, and shape parameter $\gamma > 1$, the per-lane flow $Q(\rho)$ and speed $V(\rho) = Q(\rho)/\rho$ are defined for $0 < \rho < \kappa$ as
\begin{subequations}
	\label{eq:mfd}
	\begin{align}
		Q(\rho) &= \left((u\rho)^{-\gamma} + \left(w(\kappa - \rho)\right)^{-\gamma}\right)^{-1/\gamma}, \\
		V(\rho) &= u \left(1 + \left(\frac{u\rho}{w(\kappa - \rho)}\right)^{\gamma}\right)^{-1/\gamma},
	\end{align}
\end{subequations}
with $V(0) = u$ and $V(\rho) = 0$ for $\rho \ge \kappa$.
The speed function $V(\rho)$ is continuously differentiable for all $\rho \in [0, \kappa)$ and approaches the triangular MFD as $\gamma \to \infty$.
The critical density $\rho_c$ at which $Q(\rho)$ attains its maximum is given analytically by
\begin{equation}
	\label{eq:rhoc}
	\rho_c = \kappa \, \frac{w^{a}}{u^{a} + w^{a}},
\end{equation}
where $a = \gamma / (\gamma + 1)$.

The cumulative travel distance traversed by a virtual vehicle inside the area from time $0$ to time $t$ is defined by
\begin{equation}
	\label{eq:z}
	z(t) = \int_0^t v(s)\,\mathrm{d}s.
\end{equation}
A vehicle entering the area at time $\tau$ for pair $(i, j)$ completes its trip distance at time $t$ satisfying $z(t) - z(\tau) = B_{ij}$.
Let $A_j(t)$ denote the cumulative number of vehicles that have completed their distance and arrived at exit $j$ by time $t$, and let $N_j^{D}(t)$ denote the cumulative outflow discharged from exit $j$ into the downstream network.
The exit queue is then $Q_j(t) = \max\{A_j(t) - N_j^{D}(t), 0\}$, and the sending flow offered by exit $j$ to its downstream node over step $\Delta t$ is
\begin{equation}
	\label{eq:exit_demand}
	D_j(t) = \frac{\max\{A_j(t + \Delta t) - N_j^{D}(t), 0\}}{\Delta t}.
\end{equation}
At the exit node, the merging priority of the area exit is set equal to $D_j(t)$ so that its unit matches the capacity-based priorities of standard LTM links.

On the receiving side, the baseline formulation of \citet{Jin2020bathtub} imposes no inflow cap, allowing vehicles to enter freely until gridlock occurs at $\rho \ge \kappa$.
Optionally, UNsim-MFD provides two extensions that are disabled by default to preserve fidelity to \citet{Jin2020bathtub}.
First, an aggregate inflow limit divides the remaining storage $L\kappa - n(t)$ equally across the $I$ entry nodes:
\begin{equation}
	\label{eq:inflow_limit}
	S_i^{\mathrm{agg}}(t) = \frac{\max\{L\kappa - n(t), 0\}}{I \, \Delta t}.
\end{equation}
Second, a node-specific entry capacity $C_i$ can be imposed at each entry node $i$, optionally modulated in the congested regime by the ratio of congested MFD flow to capacity:
\begin{equation}
	\label{eq:entry_cap}
	S_i^{\mathrm{node}}(t) = C_i \, \frac{Q(\max\{\rho(t), \rho_c\})}{Q(\rho_c)}.
\end{equation}
Because $\mathrm{d}Q / \mathrm{d}\rho = 0$ at $\rho = \rho_c$, \cref{eq:entry_cap} remains continuously differentiable across the critical density.
When multiple inflow constraints are active, the receiving flow of entry $i$ is their minimum.

\subsection{Dynamic Route Choice}
\label{sec:routing}

Route choice follows a dynamic user optimal (DUO) logit model with a fixed logit scale parameter $\theta_{\mathrm{logit}} > 0$ \citep{Seo2026unsim}.
At each route-update interval, link travel times are evaluated from time-averaged link traversal times, and time-varying congestion tolls $\tau_l(t) \ge 0$ (expressed in equivalent seconds of travel time) are added to the generalized link cost.
For an area, route choice operates on an augmented routing graph in which each valid entry-exit pair $(i, j)$ acts as a directed edge connecting node $i$ to node $j$.
The generalized travel cost of pair $(i, j)$ at time $t$ combines the instantaneous in-area travel time, the expected waiting time at exit $j$, and any tolls on the entry or exit:
\begin{equation}
	\label{eq:pair_cost}
	c_{ij}(t) = \frac{B_{ij}}{\max\{v(t), v_{\min}\}} + \frac{Q_j(t)}{\max\{q_j^{\mathrm{out}}(t), q_{\min}\}} + \tau_i^{\mathrm{in}}(t) + \tau_j^{\mathrm{out}}(t),
\end{equation}
where $q_j^{\mathrm{out}}(t)$ is the outflow rate of exit $j$ during the preceding time step, and $v_{\min} = 0.01\text{ m/s}$ and $q_{\min} = 10^{-3}\text{ veh/s}$ prevent division by zero.
Including the exit waiting-time term in \cref{eq:pair_cost} is essential; omitting it causes traffic to continue routing toward congested exits such as bottlenecked on-ramps.

Given the edge costs on the augmented graph, shortest-path costs to every destination $s$ are computed, and logit choice probabilities are obtained at every node.
At an entry node $i$, the total probability of entering the area for destination $s$ equals the sum of choice probabilities over all exit pairs $(i, j)$ originating at $i$.
Dividing each pair probability by this sum yields the conditional exit-splitting ratio $\pi_{ij}^{s}(t)$, which specifies the fraction of destination-$s$ inflow at entry $i$ that is assigned to exit $j$.
Once a vehicle enters the area, its assigned exit $j$ and trip distance $B_{ij}$ remain fixed until completion.

\subsection{Exit-Bin Discretization and End-to-End Differentiability}
\label{sec:discretization}

Tracking cumulative curves separately for every entry-exit pair $(i, j)$ causes memory requirements to scale with the product of entry count, exit count, destination count, and time horizon.
In order to reduce state dimensionality and remove dependence on the number of entries, UNsim-MFD stores active trips in a ring buffer indexed by exit node $j$, destination $s$, and discrete completion-distance bin $k$.
A vehicle entering at cumulative distance $z$ for pair $(i, j)$ completes its trip at cumulative distance $z + B_{ij}$; after registration into the corresponding completion-distance bins of exit $j$, its entry index $i$ is no longer required.

Let the bin width be $h = u \Delta t / m$, where $m$ is the number of bins per free-flow step (default $m = 4$).
During time step $t$, the cumulative travel distance advances from $z_t$ to $z_{t+1}$.
Rather than using the first-order Euler update of \citet{Jin2020bathtub}, which overestimates speeds during congestion build-up at practical time steps, UNsim-MFD employs a second-order midpoint extrapolation of occupancy:
\begin{subequations}
	\label{eq:z_update}
	\begin{align}
		\tilde{n}_t &= \max\!\left\{\frac{3}{2} n_t - \frac{1}{2} n_{t-1}, \ 0\right\}, \\
		z_{t+1} &= z_t + V\!\left(\frac{\tilde{n}_t}{L}\right)\Delta t,
	\end{align}
\end{subequations}
with $\tilde{n}_0 = n_0$.
Vehicles entering during step $t$ for pair $(i, j)$ and destination $s$, denoted $f_{ij}^{s}(t)$, are distributed uniformly over the completion-distance interval $[z_t + B_{ij}, \, z_{t+1} + B_{ij}]$.
The fraction of this interval overlapping bin $[k h, (k+1)h)$ is added to the bin array at $(j, s, k)$.
Conversely, trips completing during step $t$ are extracted by summing the bin contents overlapped by $[z_t, z_{t+1}]$, and bins fully passed by $z_{t+1}$ are cleared for reuse in the ring buffer.

A key discretization condition is required to preserve accurate AD with respect to MFD parameters and trip distances.
If a trip distance $B_{ij}$ is shorter than the free-flow step distance plus one bin width, the lower endpoint $z_t + B_{ij}$ can fall inside the bin containing $z_{t+1}$, which has already been partially completed during step $t$.
Clamping such arrivals to the next uncompleted bin boundary creates a sawtooth response in total travel time as parameters vary, causing AD to return local sawtooth slopes that disagree with finite differences.
In order to eliminate this artifact, every pair distance is enforced to satisfy the lower bound
\begin{equation}
	\label{eq:min_length}
	B_{ij} \ge u \Delta t \left(1 + \frac{1}{m}\right)
\end{equation}
with a small numerical safety margin of $0.1{\%}$.
At bin edges, piecewise-linear overlap weights are formulated so that derivative contributions across adjacent bins sum to zero even when an endpoint coincides with an integer bin boundary in single-precision arithmetic.
All operations in the time loop are pure array transformations executed without checkpointing in 32-bit floating-point arithmetic, allowing reverse-mode AD through the entire simulation horizon for both MFD parameter calibration and dynamic toll optimization.

\subsection{Computational Cost}
\label{sec:cost}

Replacing $E_{\mathrm{street}}$ local LTM links with a bathtub area removes those links, but adds $I$ auxiliary entry links, $J$ auxiliary exit links, and $P \le I J$ entry-exit pairs, where $I$ is the number of entry nodes, $J$ is the number of exit nodes, and $P$ is the number of valid entry-exit pairs.
Let $T$ be the number of time steps, $R$ the number of route updates, $N_{\mathrm{dest}}$ the number of destinations, $E_{\mathrm{LTM}}$ the number of non-area LTM links, and $E_{\mathrm{total}} = E_{\mathrm{LTM}} + I + J$.

Computation time is $O(T E_{\mathrm{total}} N_{\mathrm{dest}})$ for LTM links and $O(T P m N_{\mathrm{dest}})$ for the bathtub area.
Memory usage is $O(T E_{\mathrm{total}} N_{\mathrm{dest}})$ for LTM links, $O(T (I + J m) N_{\mathrm{dest}})$ for the bathtub area, and $O(R (E_{\mathrm{LTM}} + P) N_{\mathrm{dest}})$ for routing.

Therefore, replacing local LTM links with a bathtub area reduces computation time and memory when $E_{\mathrm{street}}$ is much larger than $I + J$ and $P$.

\section{Two-Layer Sioux Falls Testbed Scenario}
\label{sec:testbed}

This section defines the two-layer Sioux Falls testbed, referred to as {\it SF2}, which serves as a benchmark for comparing the full LTM and hybrid bathtub representations under identical freeway and ramp infrastructure.

\subsection{Network Scenario Parameters}
\label{sec:topology}

\begin{figure}[tbp]
	\centering
	\includegraphics[width=0.7\linewidth]{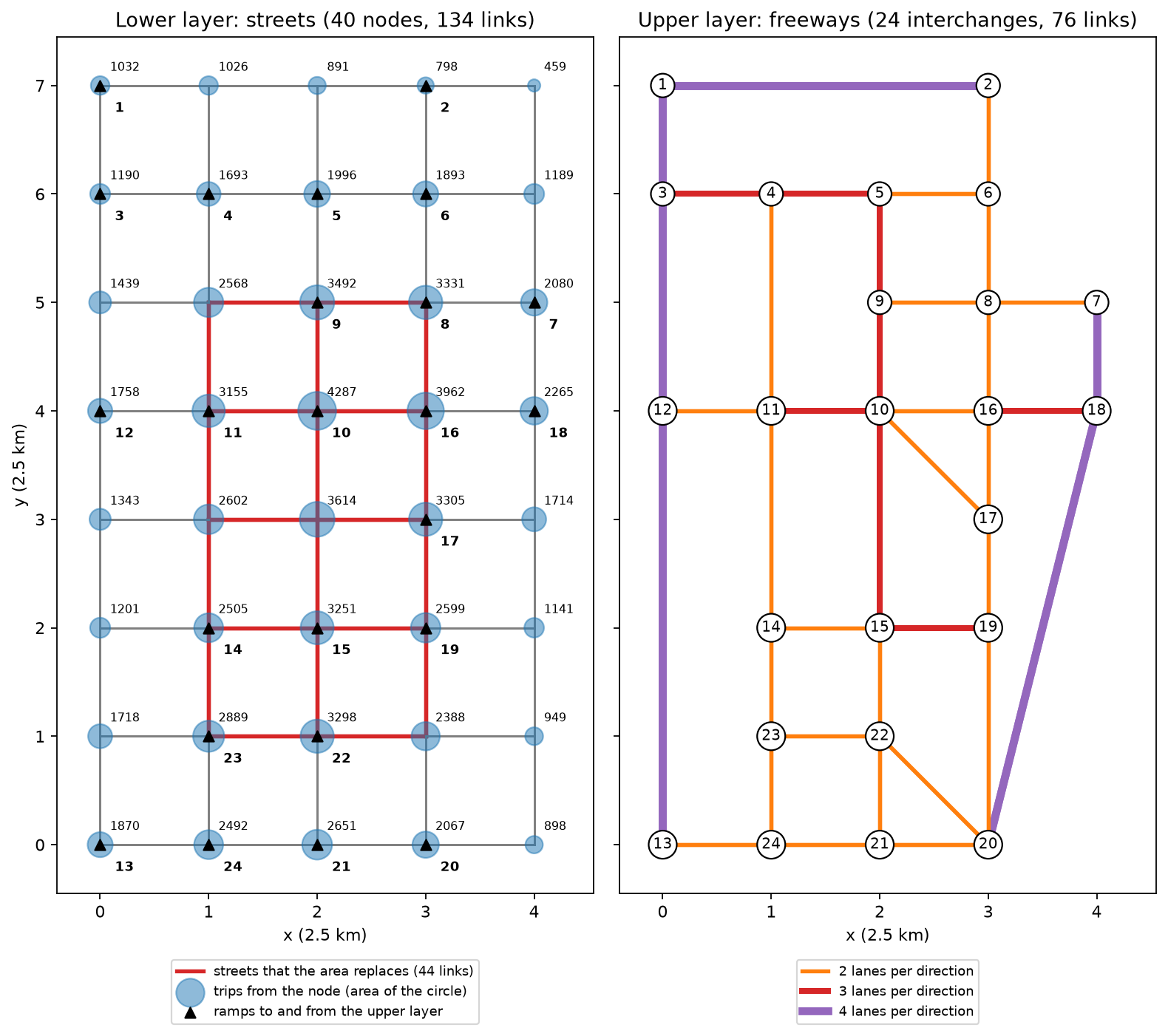}
	\caption{Two-layer Sioux Falls testbed topology and spatial origin demand distribution. In the bathtub version, the central 44 street links highlighted in red are replaced by a single macroscopic area.}
	\label{fig:structure}
\end{figure}

The testbed consists of an upper freeway layer derived from the Sioux Falls network \citep{LeBlanc1975} and a lower urban street layer covering the same spatial extent (\cref{fig:structure}).
The Sioux Falls link topology, capacity classes, and origin-destination (OD) demand matrix are obtained from the UXsim \citep{seo2025joss} data archive (originating from \citet{tnrct2021network}).
The 24 interchanges are placed on a $5 \times 8$ rectangular lattice following the schematic layout of \citet{LeBlanc1975}, with a lattice spacing of $2{,}500\text{ m}$ (covering $10\text{ km} \times 17.5\text{ km}$).
The $2{,}500\text{ m}$ spacing prevents excessive logit detours under free-flow conditions at a logit scale parameter of $1/60\text{ s}^{-1}$.
Freeway link lengths are computed directly from the lattice positions, and lane counts (2, 3, or 4 lanes per direction) are assigned according to the capacity classes in the source dataset.

The lower layer is a uniform $5 \times 8$ grid of 40 street nodes and 134 directed street links, each with 1 lane, a free-flow speed of $12.5\text{ m/s}$, a capacity of $0.5\text{ veh/s}$, and a backward wave speed of $5.0\text{ m/s}$.
In the LTM version, all 134 street links are simulated explicitly with LTM dynamics.
In the bathtub version, the congested area in the street links (comprising 15 boundary nodes and 44 directed street links) is replaced by a single macroscopic area whose 15 boundary nodes serve as both entries and exits, while the remaining 90 outer street links remain explicit LTM links in both versions.
The upper and lower layers are connected exclusively at the 24 interchange locations by pairs of 2-lane on-ramps and off-ramps ($1{,}500\text{ m}$ long, $10\text{ m/s}$ free-flow speed).
All freeway links, on-ramps, off-ramps, and outer street links are identical LTM links in both versions.
Aggregating only this central subgrid improves spatial homogeneity relative to aggregating the entire grid: at peak accumulation in the toll-free LTM simulation, the length-weighted coefficient of variation of street link densities drops from $0.62$ (with $49{\%}$ of links above critical density) across all 134 links to $0.21$ (with $98{\%}$ of links above critical density) across the 44 core links; this is intended to obtain MFD close to well-defined one \citep{Geroliminis2011mfd}.
Nevertheless, the subgrid still does not strictly satisfy the conditions for a well-defined MFD \citep{Geroliminis2011mfd}, because the density coefficient of variation rises to $0.45$--$0.81$ during unloading and the mean Manhattan trip distance across the core is $3.70\text{ km}$ (about $1.5$ block lengths).

At each interchange location, the underlying street node is split into an upstream node (receiving incoming streets and origin traffic, and feeding the on-ramp) and a downstream node (receiving the off-ramp, feeding outgoing streets, and terminating trips), linked by a short 5-lane through link ($260\text{ m}$, $12.5\text{ m/s}$).
This split prevents vehicles exiting a freeway via an off-ramp from immediately re-entering the freeway at the same interchange under logit route choice, which otherwise creates artificial FIFO blocking on off-ramps when on-ramps saturate.
Every street node also has a dedicated origin node connected by a $300\text{ m}$ connector link, because LTM nodes with incoming links do not directly generate demand in UNsim.
In the bathtub version, pair distances $B_{ij}$ are set to the Manhattan distance on the street grid multiplied by a detour factor of $1.010$ measured from the LTM trajectories traversing the central subgrid, minus the short through-link length where applicable.
Exit queues at all 15 area boundary nodes are included in $n(t)$ ($J_{\mathrm{in}}$ contains all exits), and the aggregate inflow limit in \cref{eq:inflow_limit} is enabled while node-specific entry capacities in \cref{eq:entry_cap} are disabled.
\Cref{tab:scenario} summarizes the testbed parameters.

All trips originate and terminate on the lower street layer.
Each zone's demand from the Sioux Falls OD matrix is spatially distributed over the 40 street nodes using isotropic Gaussian weights centered at the corresponding interchange with a standard deviation of one lattice spacing ($2{,}500\text{ m}$), and scaled to a total of $85{,}000\text{ vehicles}$.
Demand enters over $0$--$3{,}600\text{ s}$ in three $1{,}200\text{ s}$ intervals with flow ratios $0.7$, $1.3$, and $0.7$.
The simulation runs for $9{,}000\text{ s}$ ($\Delta t = 20\text{ s}$) so that all vehicles complete their trips.

\begin{table}[tb]
	\centering
	\small
	\caption{Network and simulation parameters of the two-layer Sioux Falls testbed.}
	\label{tab:scenario}
	\begin{tabular}{ll}
		\toprule
		Parameter & Value \\
		\midrule
		Upper layer (freeways) & 24 interchanges, 76 links \\
		Freeway free-flow speed & $25.0\text{ m/s}$ \\
		Freeway lanes per direction & 2, 3, or 4 (by data class) \\
		Lower layer (streets, LTM version) & 40 nodes, 134 links, 1 lane \\
		Lower layer (bathtub version) & 44 core links (15 nodes) as one area, 90 outer LTM links \\
		Street free-flow speed & $12.5\text{ m/s}$ \\
		Ramps (on-ramps and off-ramps) & 24 pairs, $1{,}500\text{ m}$, $10.0\text{ m/s}$, 2 lanes \\
		Capacity per lane & $0.5\text{ veh/s}$ \\
		Backward wave speed (all LTM links) & $5.0\text{ m/s}$ \\
		Total demand & $85{,}000\text{ veh}$ (0--3{,}600 s; ratio $0.7 : 1.3 : 0.7$) \\
		Origin connector merge priority & $2.0\text{ veh/s}$ \\
		Simulation horizon and time step & $9{,}000\text{ s}$, $\Delta t = 20\text{ s}$ \\
		Route choice and logit scale parameter & DUO logit, $\theta_{\mathrm{logit}} = 1/60\text{ s}^{-1}$ (fixed) \\
		Node model & Strict FIFO (4 segments) \\
		Bathtub detour factor & $1.010$ (Manhattan metric) \\
		Floating-point precision & 32-bit (no checkpointing) \\
		\bottomrule
	\end{tabular}
\end{table}

As mentioned in \cref{sec:cost}, the computational cost of the bathtub model is lower than link-based model only if significant number of links are aggregated.
This {\it SF2} scenario does not satisfy this requirement.
Thus, this scenario is not intended to demonstrate the computational efficiency of the hybrid model; instead, it intends to demonstrate how the hybrid model behaves by using a tractable, simple scenario.

\subsection{MFD Calibration}
\label{sec:demand_cal}

The four parameters $(u, w, \kappa, \gamma)$ of the MFD in \cref{eq:mfd} are calibrated against the LTM simulation using reverse-mode AD and the Adam optimizer \citep{Kingma2015}.
Let $\mathrm{TTT}_r$ and $\mathrm{TTD}_r$ denote the total travel time (TTT) and total travel distance (TTD) over scope $r \in \{\text{all}, \text{streets}, \text{freeways}\}$ (where $\text{streets}$ refers to the 44 central street links in the LTM version and the bathtub area in the hybrid version), let $n_g(t)$ denote the 5-minute average vehicle accumulation for layer $g \in \{\text{streets}, \text{freeways}\}$, and let superscript $\star$ denote the LTM reference.
The calibration objective balances the relative squared errors of these six aggregate totals and the two accumulation time series:
\begin{equation}
	\label{eq:cal_loss}
	\begin{aligned}
		\mathcal{L}_{\mathrm{cal}}(u, w, \kappa, \gamma)
		&= \frac{1}{2}\left(\frac{1}{6}\sum_{r \in \{\text{all}, \text{streets}, \text{freeways}\}}\!\left[\left(\frac{\mathrm{TTT}_r - \mathrm{TTT}_r^{\star}}{\mathrm{TTT}_r^{\star}}\right)^{2} + \left(\frac{\mathrm{TTD}_r - \mathrm{TTD}_r^{\star}}{\mathrm{TTD}_r^{\star}}\right)^{2}\right]\right. \\
		&\qquad \left.+ \frac{1}{2}\sum_{g \in \{\text{streets}, \text{freeways}\}} \frac{\sum_{t}\left(n_g(t) - n_g^{\star}(t)\right)^{2}}{\sum_{t} n_g^{\star}(t)^{2}}\right).
	\end{aligned}
\end{equation}
Optimization is performed in log-transformed variables $(\log u, \log w, \log \kappa, \log(\gamma - 1))$ to enforce positivity and $\gamma > 1$.
Including the time-series terms in \cref{eq:cal_loss} prevents the free-flow speed $u$ from drifting above physically realistic street speeds, which occurs when calibrating on aggregate totals alone.

\section{Experimental Results on the Sioux Falls Testbed}
\label{sec:results}

This section reports the benchmark results on the two-layer Sioux Falls testbed.
We first evaluate MFD calibration and toll-free traffic state agreement between the LTM and bathtub versions, and then examine dynamic freeway congestion pricing optimized via AD.
All gradient-based experiments are executed in 32-bit floating-point arithmetic using JAX on a GPU without checkpointing.

\subsection{MFD Calibration and Toll-Free Traffic States}
\label{sec:toll_free}

\begin{figure}[tbp]
	\centering
	\includegraphics[width=0.52\linewidth]{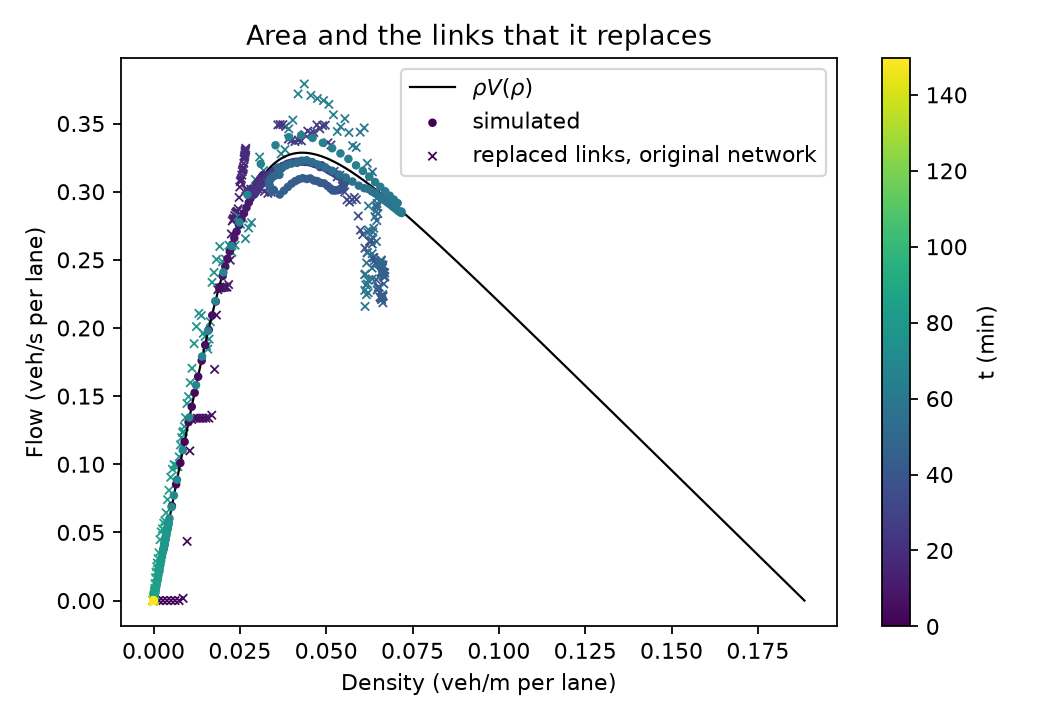}
	\caption{Calibrated MFD and realized flow-density states in the toll-free Sioux Falls testbed.}
	\label{fig:mfd_states}
\end{figure}

Calibrating the MFD with \cref{eq:cal_loss} yields $u = 13.10\text{ m/s}$, $w = 2.485\text{ m/s}$, $\kappa = 0.1885\text{ veh/m}$ per lane, and $\gamma = 2.730$, achieving a calibration loss of $0.0253$.
Both the calibrated free-flow speed ($13.10\text{ m/s}$) and jam density ($0.1885\text{ veh/m/lane}$) exceed the underlying link values ($12.5\text{ m/s}$ and $0.140\text{ veh/m/lane}$), and the resulting MFD capacity is approximately $0.33\text{ veh/s/lane}$ at a critical density near $0.043\text{ veh/m/lane}$.
\Cref{fig:mfd_states} shows the calibrated MFD curve together with the realized flow-density trajectories of the bathtub area and the 44 replaced LTM street links.
Both representations enter the congested branch beyond critical density, reaching a maximum density of $0.067\text{ veh/m/lane}$ in the LTM version and $0.072\text{ veh/m/lane}$ in the bathtub version.
In the LTM version, the aggregate flow drops from roughly $0.37$ to $0.22\text{ veh/s/lane}$ with hysteresis (lower flow during loading than unloading), whereas the bathtub states stay near $0.29\text{ veh/s/lane}$ at peak density and track the calibrated curve closely except for slight downward shifts caused by exit queues included in $n(t)$.

\Cref{tab:toll_free} compares the toll-free macroscopic metrics of both versions across layers.
All $85{,}000$ vehicles complete their trips within the $9{,}000\text{ s}$ horizon in both versions.
Freeway average delay ($44{\%}$ vs.\ $46{\%}$), outer street average delay ($19{\%}$ vs.\ $17{\%}$), and distance shares across layers agree closely, with core street TTD differing by only $3.5{\%}$.
However, network-wide TTT is $9.3{\%}$ ($2{,}485\text{ veh-h}$) lower in the bathtub version, driven by shorter travel times on the core area ($-892\text{ veh-h}$), off-ramps ($-667\text{ veh-h}$), origin connectors and demand queues ($-444\text{ veh-h}$), and through links ($-381\text{ veh-h}$).
The largest relative discrepancy remains on off-ramps, where average delay is $35{\%}$ in the LTM version but only $2{\%}$ in the bathtub version.

\begin{table}[tb]
	\centering
	\small
	\caption{Toll-free macroscopic performance metrics of the LTM and bathtub versions.}
	\label{tab:toll_free}
	\begin{tabular}{lrr}
		\toprule
		Metric & LTM version & Bathtub version \\
		\midrule
		Total travel time [veh-h] & 26,622 & 24,137 \\
		Total travel distance [thousand veh-km] & 1,029 & 1,015 \\
		Mean travel time [min] & 18.8 & 17.0 \\
		Mean delay relative to shortest free-flow time [{\%}] & 73 & 58 \\
		Freeway travel time [veh-h] & 8,399 & 8,529 \\
		On-ramp travel time [veh-h] & 2,715 & 2,683 \\
		Off-ramp travel time [veh-h] & 2,673 & 2,006 \\
		Core street or area travel time [veh-h] & 5,594 & 4,702 \\
		Outer street travel time [veh-h] & 4,801 & 4,602 \\
		Core street or area travel distance [thousand veh-km] & 129 & 125 \\
		Outer street travel distance [thousand veh-km] & 181 & 177 \\
		Freeway average delay [{\%}] & 44 & 46 \\
		Core street or area average delay [{\%}] & 95 & 78 \\
		Outer street average delay [{\%}] & 19 & 17 \\
		Off-ramp average delay [{\%}] & 35 & 2 \\
		Maximum core street density [veh/m/lane] & 0.067 & 0.072 \\
		Freeway distance share [{\%}] & 51 & 52 \\
		Core street or area distance share [{\%}] & 13 & 12 \\
		Outer street distance share [{\%}] & 18 & 17 \\
		\bottomrule
	\end{tabular}
\end{table}

\begin{figure}[p]
	\centering
	\begin{subfigure}[b]{0.84\linewidth}
		\centering
		\includegraphics[width=\linewidth]{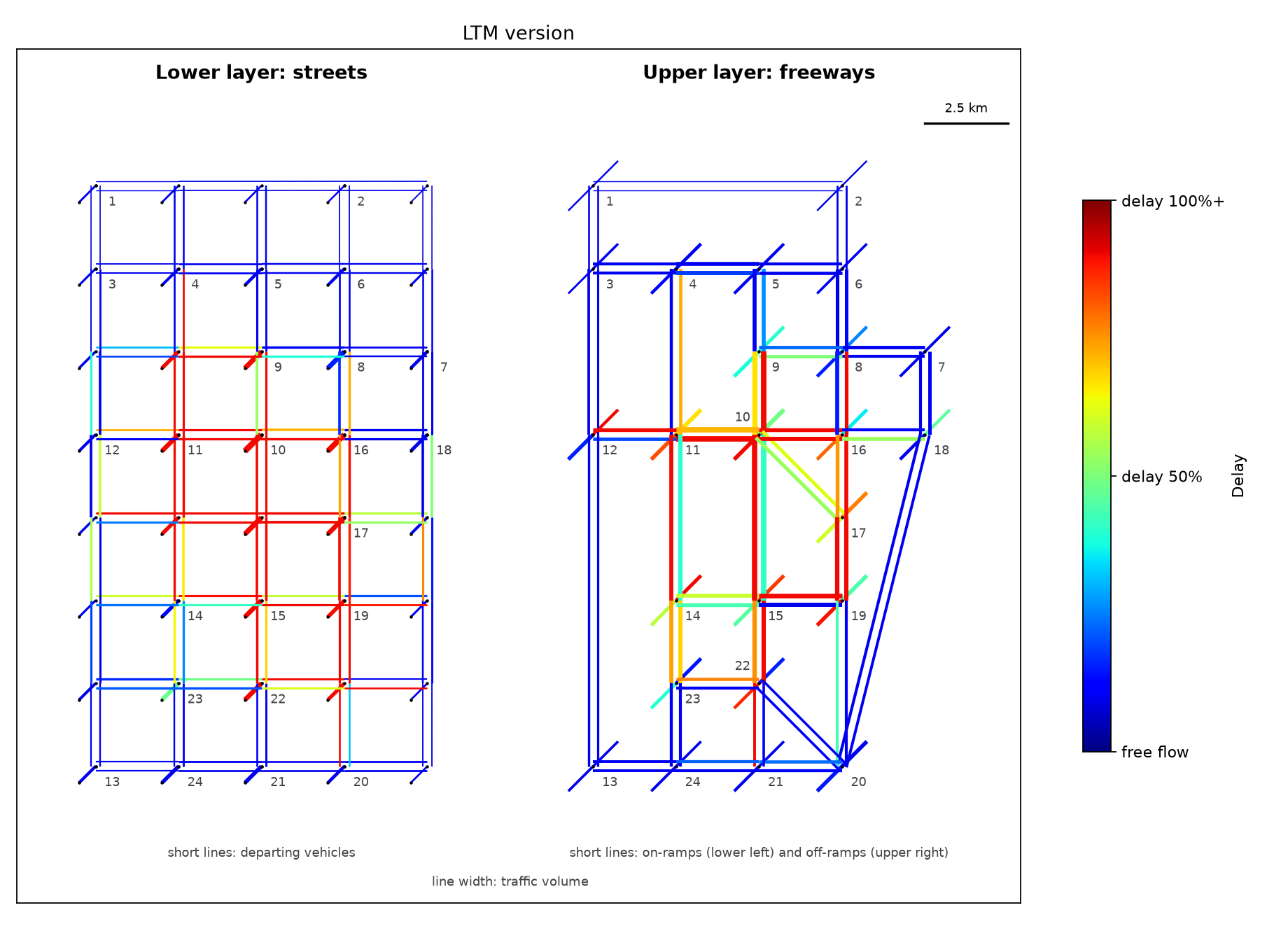}
		\caption{LTM version.}
		\label{fig:net_ltm}
	\end{subfigure}
	\vspace{4pt}
	\begin{subfigure}[b]{0.84\linewidth}
		\centering
		\includegraphics[width=\linewidth]{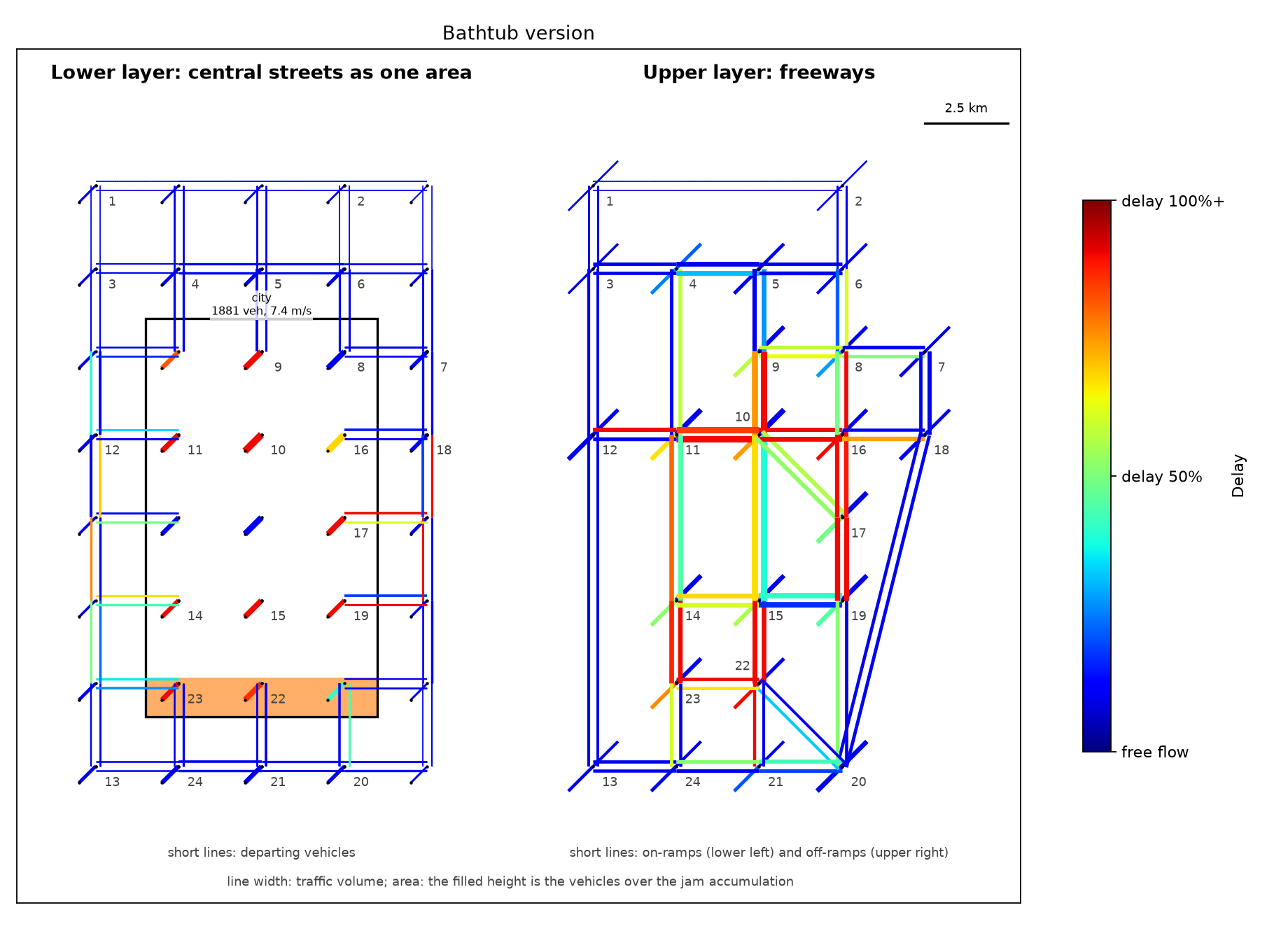}
		\caption{Bathtub version.}
		\label{fig:net_bathtub}
	\end{subfigure}
	\caption{Time-averaged network states under toll-free conditions with the lower street layer displayed to the left of the upper freeway layer.}
	\label{fig:network_avg}
\end{figure}

\Cref{fig:network_avg} visualizes the spatial distribution of time-averaged delays and traffic volumes in both versions, with the lower street layer shifted to the left of the upper freeway layer for visual clarity.
On the upper freeway layer, the heavily congested central corridors (around interchanges 9--11, 14--16, and 22--24) and the heavily loaded on-ramps align closely between the two representations.
On the lower layer, the LTM version shows severe delays concentrated in the central rectangle, which the bathtub version aggregates into a single uniform area while retaining the 90 outer street links at link resolution.
The short upper-right segments at each freeway interchange also confirm that off-ramp delays visible in the LTM version nearly vanish in the bathtub version.

In order to quantify link-level agreement across the 214 links shared by both versions (76 freeways, 24 on-ramps, 24 off-ramps, and 90 outer streets), \cref{tab:similarity} reports total ratios (bathtub over LTM), Pearson correlations, relative absolute differences $\sum |y - x| / \sum x$, and congestion overlap.
Congestion overlap is defined as the Jaccard index over link-by-5-minute cells whose mean vehicle count exceeds $1.1$ times the free-flow capacity count.
Link volumes agree very closely across all four link groups, with an overall correlation of $0.99$ and relative absolute difference of $0.06$.
Link delays also correlate strongly on freeways ($0.93$) and on-ramps ($0.91$), with congestion overlaps of $0.52$ and $0.53$, respectively, and moderately on outer streets (correlation $0.69$, overlap $0.38$).
Conversely, off-ramp congestion overlap is only $0.02$ (delay ratio $0.05$) because the aggregate inflow limit in \cref{eq:inflow_limit} never binds when peak area accumulation ($7{,}286\text{ veh}$) stays at $38{\%}$ of jam accumulation ($19{,}117\text{ veh}$).

\begin{table}[tb]
	\centering
	\small
	\setlength{\tabcolsep}{5pt}
	\caption{Link-level similarity between the bathtub and LTM versions in the toll-free state.}
	\label{tab:similarity}
	\begin{tabular}{llrrrr}
		\toprule
		Quantity & Link group & Total ratio & Correlation & Rel.\ abs.\ diff. & Congestion overlap \\
		\midrule
		Volume & All shared links & 0.99 & 0.99 & 0.06 & -- \\
		Volume & Freeways & 0.99 & 0.99 & 0.04 & -- \\
		Volume & On-ramps & 1.00 & 0.98 & 0.05 & -- \\
		Volume & Off-ramps & 1.00 & 0.97 & 0.06 & -- \\
		Volume & Outer streets & 0.98 & 0.91 & 0.12 & -- \\
		Delay & All shared links & 0.87 & 0.83 & 0.45 & 0.44 \\
		Delay & Freeways & 1.05 & 0.93 & 0.29 & 0.52 \\
		Delay & On-ramps & 0.97 & 0.91 & 0.31 & 0.53 \\
		Delay & Off-ramps & 0.05 & $-0.15$ & 1.01 & 0.02 \\
		Delay & Outer streets & 0.88 & 0.69 & 0.57 & 0.38 \\
		5-min flow & All shared links & 0.99 & 0.94 & 0.20 & -- \\
		5-min vehicles & All shared links & 0.96 & 0.89 & 0.29 & -- \\
		\bottomrule
	\end{tabular}
\end{table}

\begin{figure}[tbp]
	\centering
	\includegraphics[width=0.62\linewidth]{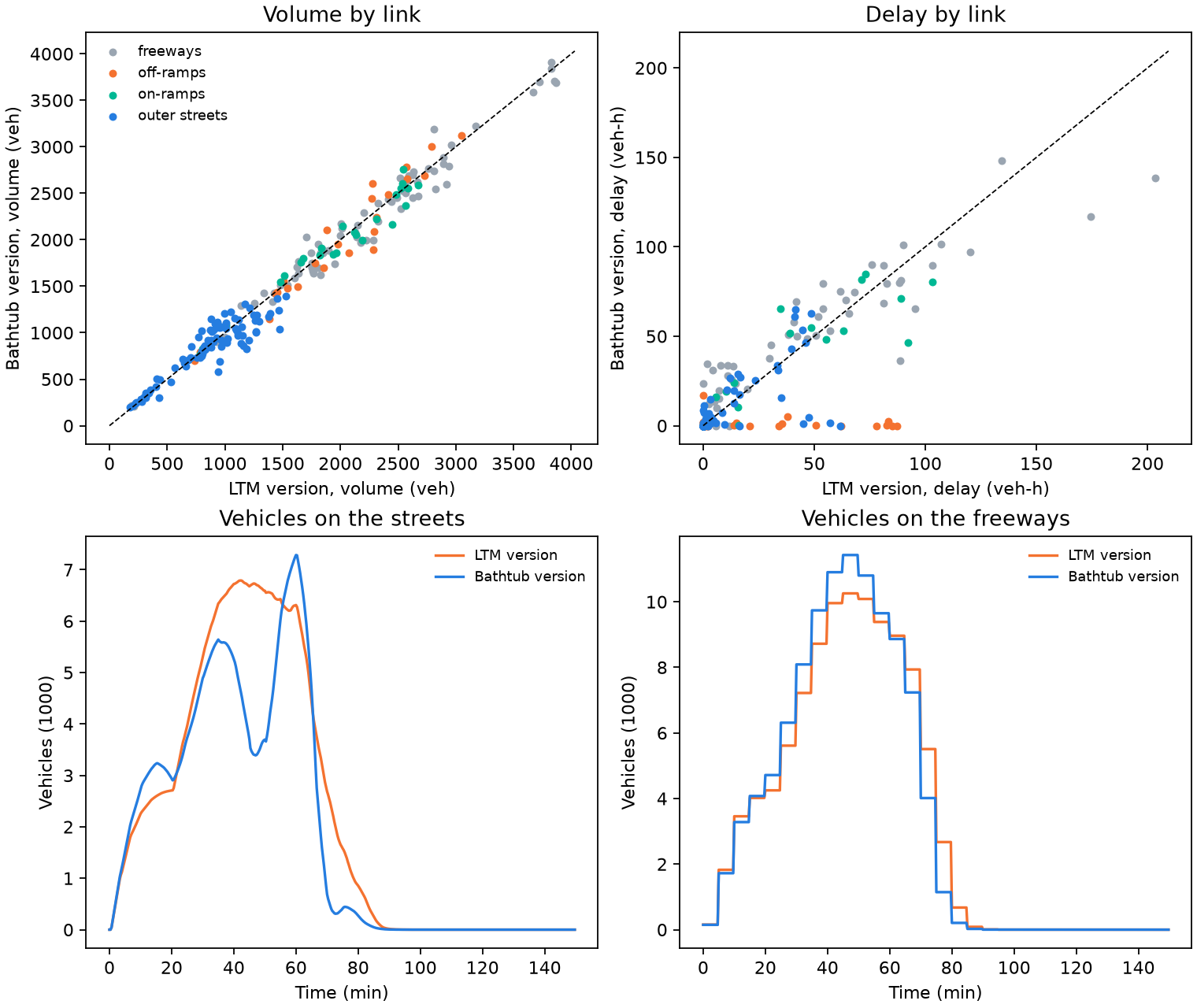}
	\caption{Link-level volume and delay comparison and temporal accumulation profiles under toll-free conditions.}
	\label{fig:similarity}
\end{figure}

\Cref{fig:similarity} illustrates the link-level scatter plots and the temporal evolution of layer accumulations.
Although the temporal correlation of vehicle accumulation is $0.94$ in the core street area and $0.99$ on the freeways, the lower-left panel reveals a pronounced dip in bathtub accumulation between 35 and 55 minutes, dropping from about $5{,}600$ vehicles at minute 35 to about $3{,}400$ at minute 47 before spiking to $7{,}286$ at minute 60, whereas the LTM core maintains $6{,}300$--$6{,}800$ vehicles over minutes 35--60.
Furthermore, stability tests under ten independent $\pm 5{\%}$ random perturbations of every OD-by-period demand entry confirm that these cross-model discrepancies are structural rather than noise: the standard deviation of TTT across perturbations is only $0.3{\%}$ in the LTM version and $0.2{\%}$ in the bathtub version, with within-model congestion overlaps of $0.91$ and $0.96$ (compared with $0.44$ between models).

Additional diagnostic tests were conducted to examine why off-ramp queues do not appear in the baseline bathtub model.
In the LTM version, during time steps when an off-ramp is congested, total outflow from the interchange node into adjacent streets averages only $51{\%}$ of the sum of incident street capacities, because congestion or saturation along a single outgoing street direction blocks all other directions through strict FIFO.
When the optional node-specific entry capacity in \cref{eq:entry_cap} is enabled at $50{\%}$ of the incident area-street capacity sum and the MFD is recalibrated, the network-wide TTT error shrinks from $-9.3{\%}$ to $+1.2{\%}$, the off-ramp delay ratio rises from $0.05$ to $1.23$ (off-ramp delay correlation from $-0.15$ to $0.89$, and overall delay correlation from $0.83$ to $0.90$), though the calibrated free-flow speed increases further to $14.24\text{ m/s}$ and overall congestion overlap remains $0.43$.
This indicates that unrestricted area inflow, rather than spatial inhomogeneity alone, is the primary driver of the toll-free TTT and off-ramp discrepancies.
Nevertheless, because the $0.5$ factor is an empirical adjustment absent from \citet{Jin2020bathtub} and a single scalar entry cap cannot distinguish directional street bottlenecks, the standard {\it SF2} benchmark retains the baseline configuration without node-specific entry capacities.

\subsection{Dynamic Freeway Congestion Pricing}
\label{sec:pricing}

In order to test gradient-based network control on {\it SF2}, we compare the toll-free baseline (No toll) against dynamic freeway link pricing (scheme F) over the exact same set of 76 freeway links in both the LTM and bathtub versions.
Decision variables are non-negative time-varying tolls $\bm{\theta} \ge \bm{0}$ (in equivalent travel-time seconds) updated every $300\text{ s}$ across the $9{,}000\text{ s}$ horizon, giving $2{,}280$ variables in total.
Ramps, street links, and origin connectors remain untolled in both versions.
The optimization problem minimizes total travel time plus a small quadratic regularization term:
\begin{equation}
	\label{eq:toll_obj}
	\min_{\bm{\theta} \ge \bm{0}} \; \mathrm{TTT}(\bm{\theta}) + \lambda \|\bm{\theta}\|_2^{2},
\end{equation}
where $\mathrm{TTT}$ is measured in vehicle-seconds and $\lambda = 10^{-3}$.
Both model versions are optimized from $\bm{\theta}^{(0)} = \bm{0}$ using projected Adam for 500 iterations with an initial step size of $30\text{ s}$, an exponential half-life of 120 iterations, $\beta_1 = \beta_2 = 0.9$, and gradient norm clipping at $10^{5}$.

\begin{figure}[tbp]
	\centering
	\includegraphics[width=0.92\linewidth]{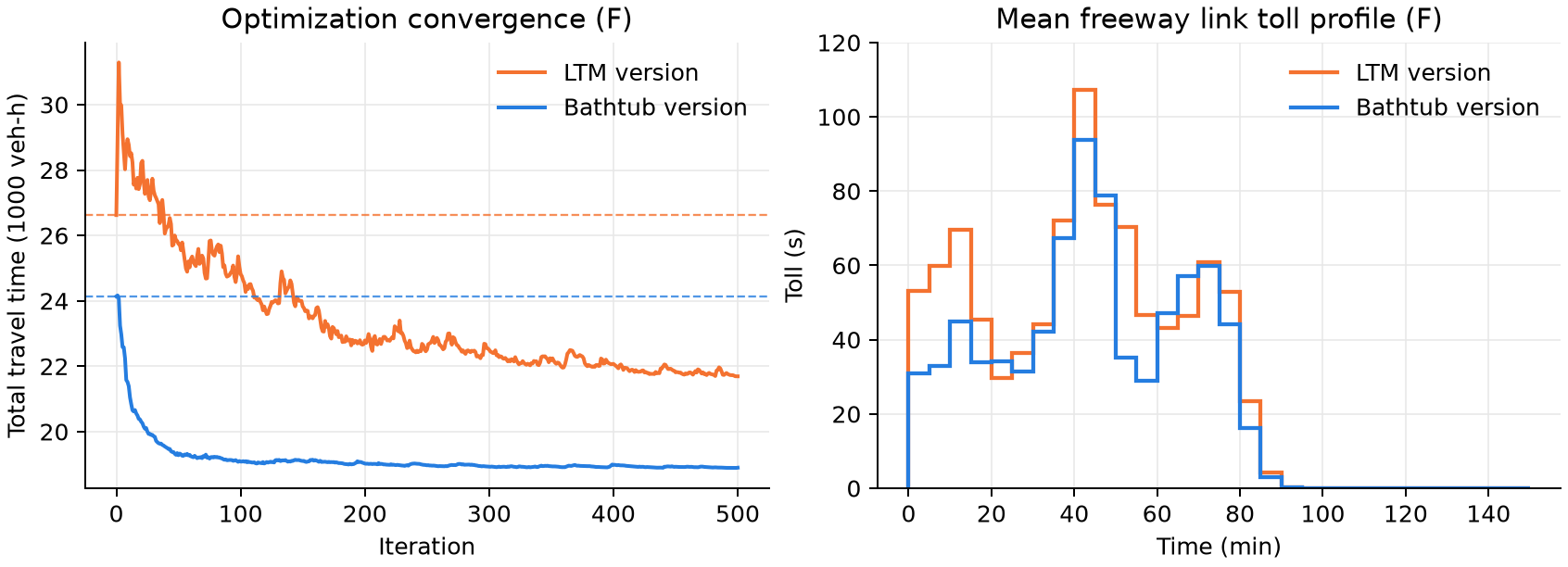}
	\caption{Optimization convergence and link-averaged temporal freeway toll profiles for scheme F in the LTM and bathtub versions.}
	\label{fig:toll_opt}
\end{figure}

\Cref{fig:toll_opt} shows the optimization trajectories and the resulting link-averaged temporal toll profiles for both versions.
Both runs reduce total travel time cleanly without encountering non-finite gradients, with median gradient norms around $1.6 \times 10^{5}$ in the LTM version and around $2.0 \times 10^{4}$ in the bathtub version.
In the LTM version, TTT rises briefly during the first few iterations before descending smoothly; between iterations 400 and 500, best TTT still decreases by about $1.2{\%}$, whereas the bathtub version has essentially plateaued (changing by about $0.1{\%}$).
The link-averaged temporal toll profiles shown in the right panel of \cref{fig:toll_opt} follow similar temporal patterns across models, with a temporal correlation of $0.85$ over the active demand period ($0$--$90\text{ min}$) and average freeway tolls of $52\text{ s}$ in LTM and $43\text{ s}$ in bathtub.
At the individual link-by-period level, however, the correlation between the two toll vectors is modest ($0.45$), reflecting the different spatial congestion patterns on the lower street layer.

\Cref{tab:pricing_layers} summarizes the macroscopic performance and layer-by-layer travel time breakdown under No toll and scheme F.
Both versions achieve comparable relative reductions in total travel time: $18.5{\%}$ in the LTM version and $21.7{\%}$ in the bathtub version.
Note that repeated executions of the identical LTM optimization command on GPU show run-to-run variation from $18.5{\%}$ to $21.8{\%}$ across three runs (best TTT $21{,}692$, $21{,}391$, and $20{,}819\text{ veh-h}$), so the $3.2$-percentage-point difference between the two versions lies within this optimization variance.
Evaluating the optimized tolls under the ten $\pm 5{\%}$ random demand perturbations confirms that these reductions remain stable within each model, averaging $18.1{\%}$ (standard deviation $0.4{\%}$) in LTM and $21.7{\%}$ (standard deviation $0.1{\%}$) in bathtub.

\begin{table}[tb]
	\centering
	\footnotesize
	\setlength{\tabcolsep}{3pt}
	\caption{Total travel time, reduction relative to No toll, layer-by-layer travel times [veh-h], and core street distance share under No toll and freeway link pricing (F).}
	\label{tab:pricing_layers}
	\begin{tabular}{llrrrrrrrrrr}
		\toprule
		Version & Case & TTT & Red.\ [{\%}] & Freeway & On-ramp & Off-ramp & Core/Area & Outer & Through & Origin & Core dist.\ [{\%}] \\
		\midrule
		LTM & No toll & 26,622 & 0.0 & 8,399 & 2,715 & 2,673 & 5,594 & 4,801 & 937 & 1,502 & 12.5 \\
		LTM & F & 21,692 & 18.5 & 5,545 & 1,992 & 2,135 & 4,993 & 4,947 & 933 & 1,146 & 14.4 \\
		\midrule
		Bathtub & No toll & 24,137 & 0.0 & 8,529 & 2,683 & 2,006 & 4,702 & 4,602 & 556 & 1,058 & 12.3 \\
		Bathtub & F & 18,890 & 21.7 & 5,304 & 1,973 & 1,935 & 4,002 & 4,424 & 523 & 728 & 12.5 \\
		\bottomrule
	\end{tabular}
\end{table}

\begin{figure}[tbp]
	\centering
	\includegraphics[width=0.72\linewidth]{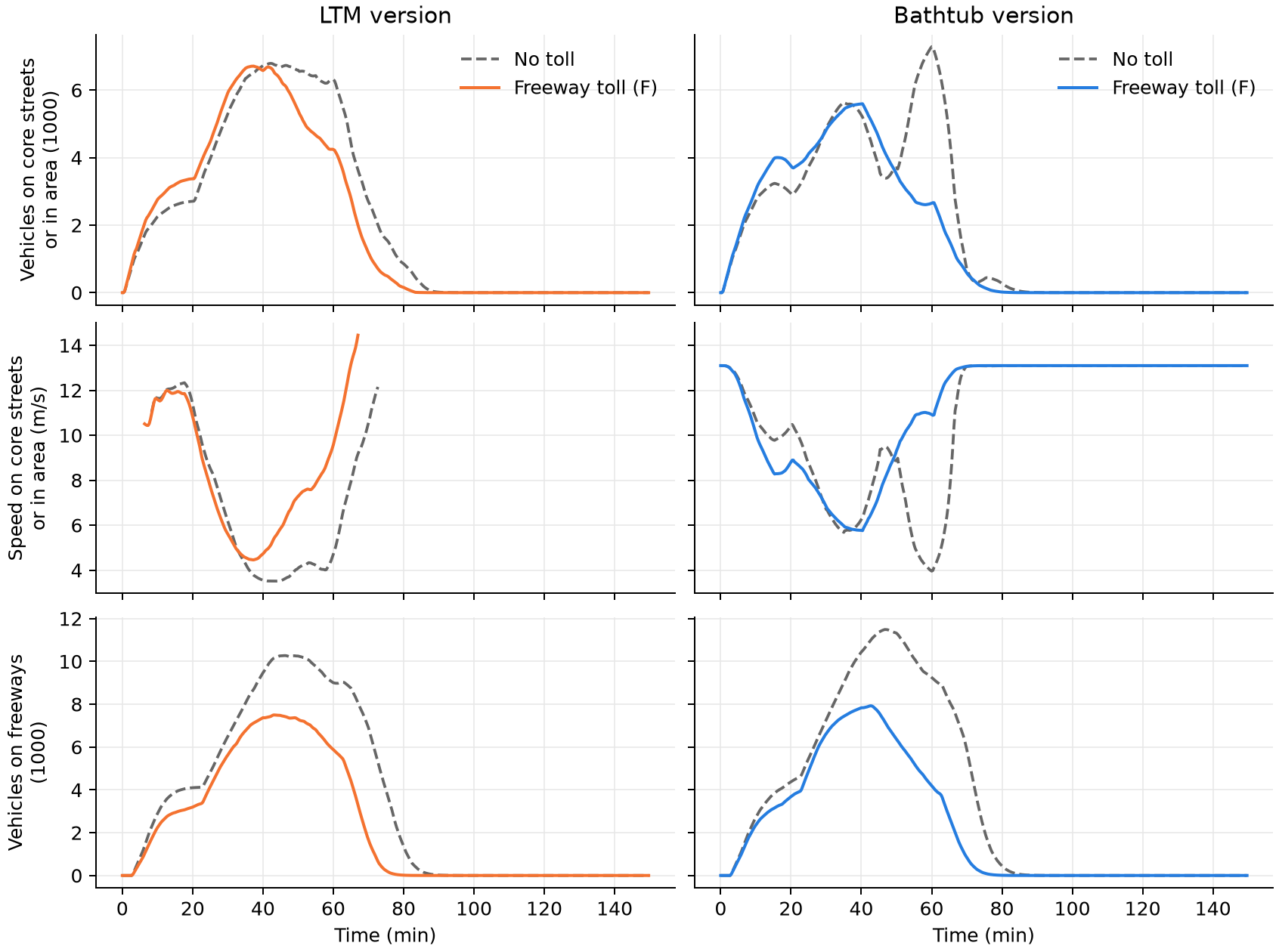}
	\caption{Evolution of core street or area and freeway accumulations and core street speed under No toll and freeway link pricing (F).}
	\label{fig:toll_state}
\end{figure}

Although the aggregate TTT reductions are comparable, \cref{tab:pricing_layers} and \cref{fig:toll_state} show distinct congestion-relief mechanisms on the lower layer.
In both versions, most savings arise on the freeway layer ($2{,}854\text{ veh-h}$ in LTM and $3{,}225\text{ veh-h}$ in bathtub), accompanied by substantial reductions on on-ramps and origin connectors.
In the LTM version, however, freeway pricing diverts a noticeable share of travel distance onto the street grid, raising the core street distance share from $12.5{\%}$ to $14.4{\%}$ (and total street distance share from $30.2{\%}$ to $34.3{\%}$) and increasing outer street travel time by $146\text{ veh-h}$, while still lowering core street travel time by $601\text{ veh-h}$ through spatial redistribution away from congested corridors.
Conversely, in the bathtub version, the core area distance share remains nearly unchanged ($12.3{\%}$ to $12.5{\%}$), outer street travel time decreases by $178\text{ veh-h}$, and area travel time drops by $700\text{ veh-h}$ as peak accumulation decreases from $7{,}286$ to $5{,}595$ vehicles and the secondary peak around minute 60 is eliminated (\cref{fig:toll_state}).

Unfortunately, the calibrated bathtub model does not currently function as a surrogate model for designing freeway tolls to be applied directly to the original LTM network.
When the scheme F tolls optimized on the bathtub version are transferred unchanged to the LTM version, total travel time increases by $9.4{\%}$ ($+2{,}507\text{ veh-h}$) relative to the toll-free baseline (averaging an $8.9{\%}$ increase, standard deviation $0.5{\%}$, under the ten $\pm 5{\%}$ demand perturbations), because travel-time savings on the freeways ($-1{,}138\text{ veh-h}$) and on-ramps ($-253\text{ veh-h}$) are outweighed by increased congestion on outer streets ($+1{,}109\text{ veh-h}$), core streets ($+982\text{ veh-h}$), origin connectors ($+804\text{ veh-h}$), off-ramps ($+631\text{ veh-h}$), and through links ($+372\text{ veh-h}$).
Because an isotropic single-area bathtub model cannot resolve directional street bottlenecks or local queue spillback onto off-ramps, matching toll-free states and aggregate pricing benefits does not guarantee direct transferability of link-level toll schedules.
Another possible reason is that the toll optimized in this simulator is too fine-grained and in a similar state to overfitting.

Regarding computational cost on {\it SF2}, single-process GPU benchmarks (NVIDIA GH200, 32-bit precision, no checkpointing) show that the bathtub version achieves nearly the same peak memory footprint as the LTM version while remaining slower per evaluation.
Specifically, one forward simulation and one value-and-gradient evaluation take $75.1\text{ ms}$ and $380.2\text{ ms}$ with $0.283\text{ GiB}$ of peak GPU memory for the LTM version (322 links), compared with $88.6\text{ ms}$ and $468.3\text{ ms}$ with $0.294\text{ GiB}$ of peak GPU memory for the bathtub version (308 links).
This behavior matches the complexity analysis in \cref{sec:cost}: eliminating the masked bin-clearing tape, pair-registration intermediates, and padded routing probabilities keeps the bathtub memory overhead within $0.011\text{ GiB}$ of LTM, whereas the $P = 15 \times 14 = 210$ routing pairs and $I + J = 30$ auxiliary links and dummy nodes still outweigh the removal of $E_{\mathrm{street}} = 44$ core street links in wall-clock time.
This is an expected result as discussed in \cref{sec:cost}.
Larger net speedups and memory savings from area aggregation are therefore expected when a single area replaces substantially more local links relative to its boundary size $I + J$.

\section{Conclusion and Limitations}
\label{sec:conclusion}

This paper presented the mathematical formulation, numerical implementation, AD design, and two-layer Sioux Falls benchmark results of UNsim-MFD, a differentiable traffic simulator hybridizing the Link Transmission Model and the MFD-Based Bathtub Model.
By coupling LTM links with a continuously differentiable MFD bathtub model and an augmented DUO logit routing graph, UNsim-MFD supports end-to-end gradient computation.
On the two-layer Sioux Falls testbed, the calibrated hybrid model closely reproduces toll-free link volumes and freeway congestion patterns, and produces a dynamic freeway congestion pricing reduction of about $20{\%}$ that is comparable to the full LTM reference.

Several technical limitations observed in the benchmark experiments should be noted for future development and application:
\begin{enumerate}
	\item \textbf{Single-area aggregation and local spillback:} A single isotropic bathtub area cannot represent FIFO-induced off-ramp queue spillback.
		In {\it SF2}, this leads to near-zero off-ramp delay ($2{\%}$ vs.\ $35{\%}$) in the baseline bathtub model, a $9.3{\%}$ shortfall in network-wide total travel time, a transient accumulation dip between 35 and 55 minutes, and distinct link-level toll allocations compared with the LTM version.
	\item \textbf{Well-defined MFD:} The case study does not strictly satisfy the conditions for a well-defined MFD \citep{Geroliminis2011mfd}.
		Generating areas with well-defined MFDs by AD capability would be an interesting research direction.
	\item \textbf{Direct toll transfer as a surrogate model:} Freeway tolls optimized on the bathtub model do not currently transfer directly to the full LTM network, where applying them unchanged degrades total travel time by $9.4{\%}$.
		There are several possible approaches to solve this issue (e.g., better MFD setting, coarse-grained toll), but they are left for the future studies.
	\item \textbf{Computational scaling:} Although reverse-mode memory in the bathtub version is nearly equal to that of the LTM reference on {\it SF2}, the computation time per evaluation remains higher because the 44 replaced core street links are small relative to the 30 boundary links and $210$ routing pairs.
		Quantifying the crossover network size at which hybrid area aggregation achieves a net wall-clock speedup is left for future benchmarking.
\end{enumerate}

{\small
\bibliographystyle{apalike}
%\bibliography{references,ref_slim}

\begin{thebibliography}{}

\bibitem[Daganzo, 2007]{Daganzo2007}
Daganzo, C.~F. (2007).
\newblock Urban gridlock: Macroscopic modeling and mitigation approaches.
\newblock {\em Transportation Research Part B: Methodological}, 41(1):49--62.

\bibitem[del Castillo, 2012]{delCastillo2012}
del Castillo, J.~M. (2012).
\newblock Three new models for the flow-density relationship: derivation and
  testing for freeway and urban data.
\newblock {\em Transportmetrica}, 8(6):443--465.

\bibitem[Fl{\"o}tter{\"o}d and Rohde, 2011]{flotterod2011node}
Fl{\"o}tter{\"o}d, G. and Rohde, J. (2011).
\newblock Operational macroscopic modeling of complex urban road intersections.
\newblock {\em Transportation Research Part B: Methodological}, 45(6):903--922.

\bibitem[Geroliminis and Daganzo, 2007]{Geroliminis2007mfd}
Geroliminis, N. and Daganzo, C.~F. (2007).
\newblock Macroscopic modeling of traffic in cities.
\newblock In {\em Transportation Research Board 86th Annual Meeting}.

\bibitem[Geroliminis and Sun, 2011]{Geroliminis2011mfd}
Geroliminis, N. and Sun, J. (2011).
\newblock Properties of a well-defined macroscopic fundamental diagram for
  urban traffic.
\newblock {\em Transportation Research Part B: Methodological}, 45(3):605--617.

\bibitem[Jin, 2020]{Jin2020bathtub}
Jin, W.-L. (2020).
\newblock Generalized bathtub model of network trip flows.
\newblock {\em Transportation Research Part B: Methodological}, 136:138--157.

\bibitem[Kingma and Ba, 2015]{Kingma2015}
Kingma, D.~P. and Ba, J. (2015).
\newblock Adam: A method for stochastic optimization.
\newblock In {\em International Conference on Learning Representations (ICLR)}.

\bibitem[Kuwahara and Akamatsu, 2001]{Kuwahara2001duo}
Kuwahara, M. and Akamatsu, T. (2001).
\newblock Dynamic user optimal assignment with physical queues for a
  many-to-many {OD} pattern.
\newblock {\em Transportation Research Part B: Methodological}, 35(5):461--479.

\bibitem[Lamotte and Geroliminis, 2018]{Lamotte2018}
Lamotte, R. and Geroliminis, N. (2018).
\newblock The morning commute in urban areas with heterogeneous trip lengths.
\newblock {\em Transportation Research Part B: Methodological}, 117:794--810.

\bibitem[LeBlanc et~al., 1975]{LeBlanc1975}
LeBlanc, L.~J., Morlok, E.~K., and Pierskalla, W.~P. (1975).
\newblock An efficient approach to solving the road network equilibrium traffic
  assignment problem.
\newblock {\em Transportation Research}, 9(5):309--318.

\bibitem[Mahmassani et~al., 1984]{mahmassani1984nfd}
Mahmassani, H.~S., Williams, J.~C., and Herman, R. (1984).
\newblock Investigation of network-level traffic flow relationships: some
  simulation results.
\newblock {\em Transportation Research Record}, 971:121--130.

\bibitem[Mariotte and Leclercq, 2019]{Mariotte2019}
Mariotte, G. and Leclercq, L. (2019).
\newblock Flow exchanges in multi-reservoir systems with spillbacks.
\newblock {\em Transportation Research Part B: Methodological}, 122:327--349.

\bibitem[Mariotte et~al., 2017]{Mariotte2017}
Mariotte, G., Leclercq, L., and Laval, J.~A. (2017).
\newblock Macroscopic urban dynamics: Analytical and numerical comparisons of
  existing models.
\newblock {\em Transportation Research Part B: Methodological}, 101:245--267.

\bibitem[Ran et~al., 1993]{ran1993dta}
Ran, B., Boyce, D.~E., and LeBlanc, L.~J. (1993).
\newblock A new class of instantaneous dynamic user-optimal traffic assignment
  models.
\newblock {\em Operations Research}, 41(1):192--202.

\bibitem[Seo, 2025]{seo2025joss}
Seo, T. (2025).
\newblock {UXsim}: lightweight mesoscopic traffic flow simulator in pure
  {Python}.
\newblock {\em Journal of Open Source Software}, 10(106):7617.

\bibitem[Seo, 2026]{Seo2026unsim}
Seo, T. (2026).
\newblock End-to-end differentiable network traffic simulation with dynamic
  route choice.
\newblock {\em arXiv preprint arXiv:2604.11380}.

\bibitem[{Transportation Networks for Research Core Team},
  2021]{tnrct2021network}
{Transportation Networks for Research Core Team} (2021).
\newblock Transportation networks for research.
\newblock Accessed 2021-10-01.

\bibitem[Vickrey, 2020]{vickrey2020mfd}
Vickrey, W. (2020).
\newblock Congestion in midtown {Manhattan} in relation to marginal cost
  pricing.
\newblock {\em Economics of Transportation}, 21:100152.

\bibitem[Yperman, 2007]{Yperman2007}
Yperman, I. (2007).
\newblock {\em The Link Transmission Model for Dynamic Network Loading}.
\newblock PhD thesis, Katholieke Universiteit Leuven.

\end{thebibliography}

}

\end{document}